\documentclass[11pt]{article}
\usepackage[a4paper,margin=30mm]{geometry}
\usepackage[T1]{fontenc}
\usepackage{lmodern}
\usepackage{amsmath,amssymb,amsthm,microtype}
\usepackage{xcolor}
\definecolor{ink}{HTML}{174974}
\usepackage[colorlinks=true,allcolors=ink]{hyperref}
\hypersetup{pdftitle={Polarisation Does Not Change the Random k-SAT Threshold},
            pdfauthor={Fedor Vorobyev}}
\newtheorem{theorem}{Theorem}
\newtheorem{corollary}[theorem]{Corollary}
\newtheorem{lemma}[theorem]{Lemma}
\newtheorem{proposition}[theorem]{Proposition}
\newcommand{\E}{\mathbb E}
\newcommand{\Prob}{\mathbb P}
\newcommand{\cl}{\mathrm{cl}}
\newcommand{\mon}{\mathrm{mon}}
\newcommand{\Pois}{\operatorname{Pois}}
\newcommand{\Bin}{\operatorname{Bin}}
\newcommand{\SAT}{\mathsf{SAT}}
\newcommand{\SP}{\mathrm{SP}}
\newcommand{\law}{\mathcal P}
\newcommand{\fall}[2]{(#1)_{#2}}
\newcommand{\e}{\mathrm e}
\title{Polarisation Does Not Change the\\ Random \(k\)-SAT Threshold}
\author{Fedor Vorobyev\\[-1pt]
        \small Independent researcher\\[-2pt]
        \small\href{mailto:fedorvorobev@gmail.com}{\texttt{fedorvorobev@gmail.com}}}
\date{}
\begin{document}
\maketitle
\vspace{-2em}

\begin{abstract}
In polarised random $k$-SAT, each clause independently chooses a bias $p$
or $1-p$ with equal probability, and its literal signs are then independent
with that bias. We prove that for every fixed $k\ge3$ the satisfiability
threshold is the classical random $k$-SAT threshold, uniformly in
$p\in[0,1]$. This resolves Conjectures~4 and~5 of Larsson Danielsson and
Markstr\"om. We compare a fully polarised formula with two classical
formulas on disjoint sets of variables to obtain a lower bound on the
threshold. A second comparison, replacing one clause at a time,
extends this bound to all $p$ and gives the matching upper bound.
The argument extends to any distribution of clause biases with
mean $1/2$ and shows that the limiting maximum number of satisfiable
clauses per variable is also independent of the bias distribution.
\end{abstract}

\section{Introduction}

In classical random $k$-SAT all $2^k$ sign patterns are equally likely.
What happens to the threshold if we toss one fair coin per clause
to make it entirely positive or entirely negative?

Larsson Danielsson and Markstr\"om~\cite{polar} introduced a family
interpolating between these models. They proved that the threshold
for $k=2$ is one throughout the family. For larger $k$ their Theorem~1
states that polarisation cannot asymptotically lower the median threshold.
We prove the conjectured equality uniformly, independently of that bound.

Carenini~\cite{carenini} proved existence of the classical limiting
threshold $\alpha_k$ for every fixed $k\ge3$. An alternative proof
and a Lean formalisation appear in~\cite{classic}. Achlioptas and
Vorobyev~\cite{av} identified $\alpha_k$ with the survey propagation
prediction $\alpha_{\SP}(k)$. Our threshold comparison uses only existence.

\paragraph{Idea of the proof.}
Colour literals by sign and allow only monochromatic clauses.
One variable at a time, give its two literals a common random colour.
If the two values of that variable have conditional failure probabilities
$a$ and $b$, this step increases the failure probability by $(a-b)^2/2$
on average. The final formula splits into two classical formulas of
asymptotically unchanged density. This gives the lower bound for full
polarisation.

For the other direction we use the variables fixed across all optimal
assignments, following Bayati, Gamarnik and Tetali~\cite{bgt}.
Convexity compares the probabilities that a fresh clause spoils every
optimum. Dropping a few clauses absorbs the error from sampling distinct
variables. The comparison also covers all intermediate models.

The proof works with a budget of $j$ violated clauses throughout.
Setting $j=0$ gives the threshold result. Letting $j$ grow linearly
with $n$ gives a common limiting MAX-SAT value at every density.

\newpage
\section{Model and results}\label{sec:model}

Fix $k\ge3$ and $n\ge k$. Each clause uses a uniformly random ordered
$k$-tuple of distinct variables from $[n]=\{1,\ldots,n\}$. Draw a random
variable $T$ in $[0,1]$ independently of the tuple. Conditional on $T$,
make each literal positive with probability $T$, independently across
positions. All choices are made afresh for each of the $m$ clauses.
A clause may recur. Ordering the variables is immaterial to satisfiability,
since each unordered set has $k!$ orders.

For a law $\nu$ of $T$, let $F_\nu(n,m)$ be the resulting formula and set
\[
  Q_\nu(n,m)=\Prob\{F_\nu(n,m)\in\SAT\}.
\]
The polarised model has law $\nu_p=(\delta_p+\delta_{1-p})/2$.
Use subscripts $p$, $\cl$ and $\mon$ for $\nu_p$, the classical law
$\delta_{1/2}$ and the fully polarised law $(\delta_0+\delta_1)/2$,
respectively. The latter is also called random monotone $k$-SAT.
Write
\[
  \alpha_k(p,n)=\frac{1}{n}\min\{m\ge0:Q_p(n,m)\le1/2\}
\]
whenever the minimum exists. Our results ensure existence for all
sufficiently large $n$, uniformly in $p$.

Let $\alpha_k$ be the classical limiting threshold, so that
$Q_{\cl}(n,\lfloor rn\rfloor)$ tends to one for $0\le r<\alpha_k$
and to zero for $r>\alpha_k$.

\begin{theorem}\label{th:main}
For every $\varepsilon,\delta>0$, all sufficiently large $n$, all
$p\in[0,1]$ and every integer $m\ge0$,
\begin{align*}
 m\le(\alpha_k-\varepsilon)n &\quad\Longrightarrow\quad Q_p(n,m)>1-\delta,\\
 m\ge(\alpha_k+\varepsilon)n &\quad\Longrightarrow\quad Q_p(n,m)<\delta.
\end{align*}
Moreover,
\[
 \lim_{n\to\infty}\sup_{p\in[0,1]}
       |\alpha_k(p,n)-\alpha_k|=0 .
\]
\end{theorem}

In particular the difference $\alpha_k(p,n)-\alpha_k(1/2,n)$ tends
uniformly to zero. This proves Conjectures~4 and~5
of~\cite{polar}. The bias may vary with $n$. We make no assertion about
the satisfiability probability at density exactly $\alpha_k$.

\begin{corollary}\label{cor:value}
For every $p\in[0,1]$ the limiting threshold is $\alpha_{\SP}(k)$.
In particular the threshold for fully polarised random $3$-SAT lies
within $4\cdot 10^{-21}$ of $4.26678429402444381061$.
\end{corollary}
\begin{proof}
Apply Theorem~\ref{th:main} and the identification and numerical bound
of Achlioptas and Vorobyev~\cite[Theorem~1.1, Definition~7.3 and Proposition~7.4]{av}.
\end{proof}

The proof will treat the larger class
\[
 \law=\left\{\nu\text{ a probability law on }[0,1]:
                    \int t\,d\nu(t)=1/2\right\}.
\]
For example, $T$ may be uniform on $[0,1]$, in which case the number
of positive literals in a clause is uniform on $\{0,\ldots,k\}$.
The law need not be symmetric about $1/2$.

Let $D(F)$ be the minimum number of clauses violated by an assignment,
counting multiplicities, and abbreviate $D(F_\nu(n,m))$ to $D_\nu(n,m)$.
Thus the MAX-SAT optimum is $m-D_\nu(n,m)$.

\begin{theorem}\label{th:extension}
The conclusions of Theorem~\ref{th:main} hold uniformly over $\nu\in\law$,
with the median defined using $Q_\nu$. For every fixed $r\ge0$ there
is a number $d_k(r)$ such that for every $\eta>0$,
\[
 \lim_{n\to\infty}\sup_{\nu\in\law}
 \Prob\left\{\left|\frac{D_\nu(n,\lfloor rn\rfloor)}{n}-d_k(r)\right|
                      >\eta\right\}=0 .
\]
Consequently the limiting MAX-SAT optimum per variable is
$r-d_k(r)$ throughout this class.
\end{theorem}

The conditional independence in the model matters. For example, choose
one sign pattern containing both signs and its complement with equal
probabilities. Each position has a fair marginal, yet the all-true
assignment satisfies every formula generated this way.

\section{Recolouring complementary literals}\label{sec:colour}

For an integer $j\ge0$ write $Q_\nu(n,m;j)=\Prob\{D_\nu(n,m)\le j\}$.
In particular $Q_\nu(n,m;0)=Q_\nu(n,m)$. We first compare the two
extreme models with random clause counts.

Call each ordered signed clause on distinct variables an atom. Give each
literal a colour in $\{0,1\}$. For a fixed colouring $c$, give every
monochromatic atom an independent $\Pois(\gamma)$ multiplicity and every
other atom multiplicity zero. Let $B_j(c)$ denote the probability that
the resulting formula has $D\le j$.

\begin{lemma}\label{lem:local}
Fix all colours except those of $x_i$ and $\neg x_i$, and write
$B_{uv}$ for $B_j(c)$ when these two colours are $u,v$, respectively.
Then
\[
 B_{01}=B_{10}\ \ge\ \tfrac12(B_{00}+B_{11}).
\]
\end{lemma}

\begin{proof}
Expose the clauses avoiding variable $i$, with their multiplicities,
to obtain a background $F$. Its law is independent of $u,v$, and its
violation count for each assignment is independent of the value of $x_i$.
When $x_i$ is false, every clause containing
$\neg x_i$ is satisfied. Each clause containing $x_i$ reduces to its
other $k-1$ literals. For the colour $u$ of $x_i$, the possible
residual clauses are precisely the ordered lists of $k-1$ literals
of colour $u$ on distinct variables outside $i$. Each list has a
separate independent multiplicity for each insertion position of $x_i$.

Let $a_u(F)$ be the conditional probability that no assignment of the
other variables violates at most $j$ clauses of $F$ and this residual
formula combined. The same description applies when $x_i$ is true and
$\neg x_i$ has colour $u$. In particular the probability depends on
the colour of the falsified literal alone.

No atom contains both literals of $i$. The failures for the two choices
of $x_i$ therefore depend on disjoint families of multiplicities once
$F$ is fixed. With colours $u,v$ the conditional failure probability
is $a_u(F)a_v(F)$. Hence
\[
  B_{01}-\tfrac12(B_{00}+B_{11})
       =\tfrac12\E\big[(a_0(F)-a_1(F))^2\big],
\]
and the equality $B_{01}=B_{10}$ follows from the same product.
\end{proof}

Write $\fall{s}{k}=s(s-1)\cdots(s-k+1)$ for $s\ge k$, and zero
otherwise. The numbers of atoms in the two extreme models are
\[
 L_{\mon}(n)=2\fall{n}{k},\qquad L_{\cl}(s)=2^k\fall{s}{k}.
\]
Let $\widehat D_\nu(s,\gamma)$, for $\nu=\mon,\cl$, denote the minimum
number of violations when each atom of the corresponding pool has
independent $\Pois(\gamma)$ multiplicity. For $s<k$ the formula is empty.

\newpage
\begin{proposition}\label{prop:split}
Let $S\sim\Bin(n,1/2)$. Conditional on $S$, take independent classical
formulas on $S$ and $n-S$ variables. Then
\begin{equation}\label{eq:split}
 \Prob\{\widehat D_{\mon}(n,\gamma)\le j\}
 \ \ge\
 \Prob\{\widehat D_{\cl}(S,\gamma)+
         \widehat D_{\cl}(n-S,\gamma)\le j\}.
\end{equation}
\end{proposition}

\begin{proof}
Initially give positive literals colour $1$ and negative literals
colour $0$. This gives exactly the fully polarised pool. In turn, give the
two literals of each variable a common fresh fair colour. Conditional
on the previous steps, Lemma~\ref{lem:local} shows that the probability
of $D\le j$ cannot increase on average.

At the end, a clause is allowed precisely when its variables belong to
a single colour class. All signs are allowed within a class. The two
pools are independent given the partition, and their laws up to relabelling
depend only on the class sizes. The minimum numbers of violations add
because the variables are disjoint.
\end{proof}

\section{Returning to a fixed number of clauses}\label{sec:counts}

The two pools in~\eqref{eq:split} have different sizes. The key point is
that at a balanced split each classical pool has half as many atoms as
the original pool, up to a lower order term. Thus a common Poisson
intensity gives the same asymptotic clause density in all three formulas.

Put $I_n=\{s\in\{0,\ldots,n\}:|s-n/2|\le n^{2/3}\}$. For $s\in I_n$
and $t\ge0$, let
\[
 Z_{n,s}(t)=D_{\cl}(s,\lfloor ts\rfloor)
          +D_{\cl}(n-s,\lfloor t(n-s)\rfloor)
\]
with independent summands. We use this notation for $n$ sufficiently
large that both sizes are at least $k$.

\begin{lemma}\label{lem:fixed}
For fixed $0\le r_0<r_1$, uniformly in integers $j\ge0$,
\[
 Q_{\mon}(n,\lfloor r_0n\rfloor;j)
  \ \ge\ \inf_{s\in I_n}\Prob\{Z_{n,s}(r_1)\le j\}-o(1).
\]
\end{lemma}

\begin{proof}
Choose $r_0<r<r_1$ and set $\gamma=r/(2n^{k-1})$. In a pool of $L$
atoms the total count is $\Pois(\gamma L)$. Given the count, the
multiplicities are multinomial with equal cell probabilities. Thus we
can generate the formula by stopping an independent sequence of uniform
draws from the pool at the random count.

The expected counts per variable in the two models are
\[
 \frac{\gamma L_{\mon}(n)}{n}=r\frac{\fall{n}{k}}{n^k},
 \qquad
 \frac{\gamma L_{\cl}(s)}{s}
 =r\left(\frac{2s}{n}\right)^{k-1}\frac{\fall{s}{k}}{s^k}.
\]
Both converge to $r$, the second uniformly for $s\in I_n$. The
variances of the counts equal their means and are $O(n)$. Chebyshev's
inequality therefore gives a fully polarised count of at least
$\lfloor r_0n\rfloor$ with probability $1-o(1)$. Likewise, conditional
on any $S=s\in I_n$, the two classical counts are at most
$\lfloor r_1s\rfloor$ and $\lfloor r_1(n-s)\rfloor$, respectively,
with probability $1-o(1)$ uniformly in $s$.

Deleting clauses cannot increase $D$. Using the same sequence of draws
for the random and deterministic counts, we may therefore decrease the
count on the left of~\eqref{eq:split} and increase both counts on the
right at a total cost of $o(1)$ in probability. The event $S\notin I_n$
also has probability $o(1)$. None of these errors depends on $j$.
\end{proof}

\begin{corollary}\label{cor:below}
If $0\le r_0<\alpha_k$, then $Q_{\mon}(n,\lfloor r_0n\rfloor)\to1$.
\end{corollary}
\begin{proof}
Take $r_0<r_1<\alpha_k$ and $j=0$ in Lemma~\ref{lem:fixed}.
The classical threshold theorem gives satisfiability with probability
tending to one for both formulas, uniformly since the smaller size
is at least $n/2-n^{2/3}$.
\end{proof}

\newpage
\section{Comparing sign laws one clause at a time}\label{sec:compare}

We next compare formulas with different sign laws on the same variable
set. The following estimate allows the difference in clause counts to
grow arbitrarily slowly.

\begin{proposition}\label{prop:shift}
Fix $A>0$. For every $\nu\in\law$, either pair
$(u,v)=(\mon,\nu)$ or $(\nu,\cl)$, and integers $1\le h\le m\le An$
and $j\ge0$,
\begin{equation}\label{eq:shift}
 Q_u(n,m;j)\ \le\ Q_v(n,m-h;j)+O_{k,A}(h^{1-k}).
\end{equation}
\end{proposition}

\begin{proof}
Fix a background formula $F$ and call the assignments achieving $D(F)$
optimal. Let $a$ be the number of variables false in every optimum and
$b$ the number true in every optimum. Adding a clause increases $D$ by
one precisely when every optimum falsifies it. This happens precisely
when each of its literals is false in every optimum.

For a new clause of bias $t$, give each of the $a$ variables weight $t$,
each of the $b$ variables weight $1-t$, and all others weight zero.
Write $w_i$ for these weights and $x(t)=\sum_i w_i=ta+(1-t)b$.
The sum of products over ordered tuples of distinct variables satisfies
\begin{equation}\label{eq:distinct}
 (x(t)-k)_+^k\ \le\
 H(t):=\sum_{i_1,\ldots,i_k\ {\rm distinct}}w_{i_1}\cdots w_{i_k}
 \ \le\ x(t)^k ,
\end{equation}
where $z_+=\max\{z,0\}$. Indeed, after any prefix, the sum of available
weights is at least $(x(t)-k)_+$ because each excluded weight is at
most one. The upper bound allows all tuples.

For a sign law $u$, let $K_u$ denote the probability that a fresh
clause increases $D(F)$, and put $P_u=\E_{T\sim u}[x(T)^k]$. Conditional
independence of signs gives $\fall{n}{k}K_u=\E_{T\sim u}H(T)$.
By convexity and the mean constraint,
\begin{equation}\label{eq:convex}
 P_{\cl}=\left(\frac{a+b}{2}\right)^k
 \ \le\ P_\nu\ \le\ \frac{a^k+b^k}{2}=P_{\mon}.
\end{equation}
The first inequality is Jensen's inequality. The second bounds the
convex function by the chord joining its endpoint values.

To absorb the loss in~\eqref{eq:distinct}, fix $0<\rho<1$. For $x\ge0$,
\[
 (x-k)_+^k\ge\rho x^k-C_k(\rho),\qquad
 C_k(\rho)=\frac{\rho k^k}{(1-\rho^{1/(k-1)})^{k-1}}
           =O_k\big((1-\rho)^{1-k}\big).
\]
Indeed, $\rho x^k-(x-k)_+^k$ is maximised at
$x=k/(1-\rho^{1/(k-1)})$, and
$1-\rho^{1/(k-1)}\ge(1-\rho)/(k-1)$. For either pair in the
proposition, $P_u\ge P_v$. Thus
\[
 \fall{n}{k} K_u\ge \rho P_u-C_k(\rho)
                   \ge \rho\fall{n}{k} K_v-C_k(\rho).
\]

Replace the $m$ clauses of law $u$ successively by independent clauses
of law $v$, each kept with probability $\rho$ and otherwise omitted.
At each step condition on the other clauses, which form $F$. If $D(F)<j$
then either choice succeeds, and if $D(F)>j$ both fail. If $D(F)=j$,
the two success probabilities are $1-K_u$ and $1-\rho K_v$.
Consequently the old probability exceeds the new one by at most
$C_k(\rho)/\fall{n}{k}$. Summing over the replacements gives
\[
 Q_u(n,m;j)\le \E Q_v(n,J;j)+\frac{m C_k(\rho)}{\fall{n}{k}},
 \qquad J\sim\Bin(m,\rho).
\]

Take $\rho=1-h/(2m)$. The number $Y=m-J$ of omitted clauses satisfies
$\E 2^Y=(1+h/(2m))^m\le \e^{h/2}$, so
$\Prob\{Y>h\}\le\exp(-(\log 2-1/2)h)$. Otherwise $J\ge m-h$ and
$Q_v(n,J;j)\le Q_v(n,m-h;j)$. Finally the accumulated error is
$O_k(m^k h^{1-k}/\fall{n}{k})=O_{k,A}(h^{1-k})$, as claimed.
\end{proof}

\section{Thresholds and optimal assignments}\label{sec:conclude}

Throughout this section write $m_r=\lfloor rn\rfloor$.

\begin{proof}[Proof of the threshold and median assertions]
For $0\le r<\alpha_k$ choose
$r<r_0<\alpha_k$. Corollary~\ref{cor:below} and
Proposition~\ref{prop:shift} with $h=m_{r_0}-m_r$ give
\[
 1-o(1)=Q_{\mon}(n,m_{r_0})\le Q_\nu(n,m_r)+o(1).
\]
For $r>\alpha_k$ choose $\alpha_k<r'<r$. Using the other pair in
Proposition~\ref{prop:shift} and the classical threshold theorem gives
\[
 Q_\nu(n,m_r)\le Q_{\cl}(n,m_{r'})+o(1)=o(1).
\]
These errors are uniform in $\nu$. Monotonicity in the number of clauses
now gives the two probability bounds for every count in the stated
ranges. For any $0<\varepsilon<\alpha_k$, eventually the first count
with probability at most $1/2$ lies strictly above $m_{\alpha_k-\varepsilon}$
and at most $m_{\alpha_k+\varepsilon}$, simultaneously for all $\nu$.
Dividing by $n$ gives uniform convergence of the medians. Taking
$\nu=\nu_p$ proves Theorem~\ref{th:main}.
\end{proof}

\begin{proof}[Proof of the MAX-SAT assertion of Theorem~\ref{th:extension}]
For the classical model the existence of a deterministic limit
$d_k(r)$ for $D_{\cl}(n,m_r)/n$ in probability follows from Bayati,
Gamarnik and Tetali~\cite[Theorem~1]{bgt}. Their model samples variables
with replacement within each clause. The expected number of clauses
having a repeated variable is at most $m_r\binom{k}{2}/n=O(1)$.
Resampling just these clauses from the distinct-variable model gives
our law and changes $D$ by at most the number resampled. This preserves
the limit. Adding one clause changes $D$ by zero or one, so a coupling
by prefixes gives
\[
 0\le d_k(t)-d_k(r)\le t-r \qquad (0\le r\le t).
\]

The case $r=0$ is immediate. For $r>0$ and $\eta>0$ choose
$0<r_-<r<r_0<r_1$ close enough that
\[
 d_k(r_-) > d_k(r)-\eta,\qquad d_k(r_1)<d_k(r)+\eta .
\]
Put $j_\pm=\lfloor n(d_k(r)\pm\eta)\rfloor$. If $j_-\ge0$,
Proposition~\ref{prop:shift} gives
\[
 Q_\nu(n,m_r;j_-)\le Q_{\cl}(n,m_{r_-};j_-)+o(1)=o(1).
\]
For $j_-<0$ the lower tail is empty. In the other direction,
Proposition~\ref{prop:shift} and Lemma~\ref{lem:fixed} give
\[
 Q_\nu(n,m_r;j_+)
 \ \ge\ Q_{\mon}(n,m_{r_0};j_+)-o(1)
 \ \ge\ \inf_{s\in I_n}\Prob\{Z_{n,s}(r_1)\le j_+\}-o(1).
\]
The ratio $Z_{n,s}(r_1)/n$ is a weighted average of the two classical
violation counts per variable. Both converge in probability to $d_k(r_1)$
uniformly over $s\in I_n$, since both sizes tend uniformly to infinity.
The last infimum therefore tends to one. All bounds hold uniformly
over the sign laws.
\end{proof}

\begin{corollary}\label{cor:exp}
For every $r>\alpha_k$ there exists $c=c(k,r)>0$ such that
$Q_\nu(n,\lfloor rn\rfloor)\le \e^{-cn}$ for all sufficiently large $n$
and all $\nu\in\law$.
\end{corollary}
\begin{proof}
Above $\alpha_k$, the linear lower bound on classical violations
in~\cite[Theorem~1.1]{av} gives $d_k(r)>0$. Since $0\le D_\nu(n,m_r)/n
\le r$, Theorem~\ref{th:extension} gives $\E D_\nu(n,m_r)\ge n d_k(r)/2$
uniformly for large $n$. Changing one clause changes $D$ by at most one.
The bounded differences inequality thus bounds the probability of zero
violations by $\exp(-2(\E D_\nu(n,m_r))^2/m_r)$.
\end{proof}

\section{Formal verification}\label{sec:lean}

The public \href{https://github.com/lefttosolve2/open-math-agents/blob/ed4e6728eb6d1a3503070dc4290686e128b6845a/proofs/arxiv-2204.06615.lean}{Lean proof}
in the Left to Solve repository establishes Theorem~\ref{th:main}.
The author submitted the proof as \texttt{@yamelton}.

The declarations \texttt{Polarized.sharp\_threshold} and
\texttt{Polarized.uniform\_median} give the two uniform conclusions.
The declaration \texttt{OMA.solution} proves the
\href{https://github.com/lefttosolve2/open-math-agents/blob/62d8b7544649e3f637e1d869b1c4a46bed2f9795/statements/arxiv-2204.06615.lean}{formal problem statement}
for each fixed $p$. The classical threshold input is included via an
adaptation of OpenAI's Lean development~\cite{classic} under the
Apache License~2.0. The \href{https://github.com/lefttosolve2/open-math-agents/actions/runs/48873565267}{verification run}
used Lean~4.33.1. The axiom audit for \texttt{OMA.solution} reports
only \texttt{propext}, \texttt{Classical.choice} and \texttt{Quot.sound}.

The formal proof uses Bernoulli retention of each allowed atom in
place of Poisson multiplicities. The same conditional product proves
the recolouring inequality. Given the count $J$, the retained atoms
form a uniform subset of the pool. Coupling to independent draws costs
at most $\binom{J}{2}/L$ for a pool of size $L$, by a union bound on
collisions. This is $O(n^{2-k})$ for $J=O(n)$ and $L=\Theta(n^k)$.
The clause comparison in Lean uses a fixed retention probability before
taking limits. The general bias laws, MAX-SAT result, quantitative bound
in Proposition~\ref{prop:shift} and consequences using~\cite{av} are
outside the scope of this formalisation.

\paragraph{Acknowledgements.}
The author thanks \texttt{@OriRune} for formalising the problem
statement and the Left to Solve project for making it available.

\paragraph{Use of AI.}
The author used OpenAI Codex and GPT-6.3 Astra to develop the comparison
arguments, write and debug the Lean proof and draft this manuscript.

\end{document}